\documentclass[twocolumn,10pt]{article}
\usepackage[letterpaper,margin=0.75in,columnsep=0.25in]{geometry}
\usepackage{graphicx,amsmath,amssymb,booktabs,natbib,hyperref}
\usepackage[font=small,labelfont=bf]{caption}
\usepackage{microtype}
\makeatletter
\renewcommand{\section}{\@startsection{section}{1}{\z@}{-10pt plus -2pt minus -2pt}{5pt plus 2pt}{\normalfont\large\bfseries}}
\renewcommand{\subsection}{\@startsection{subsection}{2}{\z@}{-8pt plus -2pt minus -2pt}{4pt plus 2pt}{\normalfont\normalsize\bfseries}}
\makeatother
\hypersetup{pdftitle={Three Kreutz comet candidates in recent Parker Solar Probe/WISPR encounters},pdfauthor={Giuseppe Conzo}}
\hypersetup{colorlinks=true,linkcolor=black,citecolor=black,urlcolor=blue}
\title{\textbf{THREE KREUTZ COMET CANDIDATES IN RECENT\\ PARKER SOLAR PROBE/WISPR ENCOUNTERS}}
\author{Giuseppe Conzo\\ Gruppo Astrofili Palidoro, Italy\\ giuconzo@gmail.com\\ ORCID: 0000-0002-2412-1558}
\date{}
\begin{document}
\maketitle
\begin{abstract}
I report a systematic search for Kreutz sungrazing comets in
public Parker Solar Probe/Wide-field Imager for Solar Probe (WISPR) data
from Encounters 22--28 (2024 December--2026 June), and three comet
candidates found in Encounters 23, 26 and 28. The official Sungrazer list
of Parker Solar Probe comets is unchanged since 2023 November and ends at
PSP-0020, although the official WISPR encounter summary pages state that
Kreutz sungrazers are visible in several recent encounters with identities
still to be determined, and formal Sungrazer confirmations in general lag
the real-time report list by more than a year. I therefore mined the
public WISPR inner-telescope Level-3 images with a shift-and-add detector
using running differences, a Kreutz motion prior and complete visual
vetting of every surviving track. On backtest windows containing six known
PSP comets the detector recovers four (67\%), with 0--1 false tracks per
encounter after visual vetting; it is sensitive to bright and medium
Kreutz comets and does not exclude fainter objects. Scanning 1\,438 frames
and visually vetting 215 tracks in Encounters 22--28, I find three
candidates not present in the PSP-001--020 list: a bright, certain Kreutz
comet on 2025 March 20 evening in Encounter~23 (stack signal-to-noise
ratio $\simeq96$); a faint plausible Kreutz comet on 2025 December 10
morning in Encounter~26 (stack SNR $\simeq14$); and a plausible Kreutz
comet on 2026 June 4 in Encounter~28 (per-frame SNR rising to 13.5
towards field exit). For the
Encounter~28 candidate I show geometrically that it is distinct, with
high confidence, from the Kreutz comets reported from Earth on 2026
June 7--9: its observed elongation from Parker Solar Probe implies a
perihelion around 2026 June 5, whereas a comet with perihelion on
June 7--9 would have been at or outside the edge of the WISPR inner field
on June 4. All three candidates were reported to the Sungrazer project on
2026 December 16. At the time of submission, official identification and
confirmation are still pending and no PSP designation has been assigned;
no confirmed discovery is claimed here. I give complete measured positions for all three candidates and discuss the
value of systematic mining of recent WISPR encounters, whose Kreutz
population is at present largely unidentified in the public record.
\end{abstract}

\section{Introduction}

The Kreutz family of sungrazing comets, fragments of a single large
progenitor on orbits with perihelia within a few solar radii of the Sun
\citep{marsden1967,knight2010}, is by far the most numerous comet
population known: more than 5\,200 sungrazers have been discovered, the great
majority of them Kreutz comets in coronagraph images from the Solar and Heliospheric Observatory
(SOHO), coordinated by the Sungrazer project \citep{jones2018}. In the
last decade the discovery space has widened to new vantage points and
instruments, among them the coronagraphs on the Solar Terrestrial
Relations Observatory, the Compact Coronagraphs (CCOR) on the GOES
satellites, and the Wide-field Imager for Solar Probe (WISPR)
\citep{vourlidas2016} on Parker Solar Probe (PSP; \citealt{fox2016}).

WISPR is a heliospheric imager, not a coronagraph: its inner telescope
(WISPR-I) covers elongations of roughly $13.5^{\circ}$--$53^{\circ}$ from
the Sun as seen from the spacecraft, which during each perihelion
encounter sweeps through the inner heliosphere at heliocentric distances
down to about $6.1\,R_{\odot}$. Because the Kreutz stream crosses the
WISPR-I field of view during the first days of each encounter, Kreutz
comets appear in WISPR images moving towards the lower-left corner of the
inner telescope and brightening rapidly as they approach the Sun. The
Sungrazer project maintains the official list of PSP comets: twenty
objects, PSP-001 to PSP-020, almost all Kreutz, credited to a small number
of finders. The most recent confirmation page for PSP comets, however,
dates to 2023 November \citep{sungrazer2026}. Since then PSP has completed Encounters 18--28,
and the official WISPR encounter summary pages for several recent
encounters state that ``a few Kreutz sungrazers are visible'' with
``exact identities still to be determined'' \citep{wispr2026}.

This lag is not specific to PSP. At the time of writing (2026 December),
the Sungrazer real-time report list is updated daily, with Kreutz reports
from LASCO and CCOR on 2026 December 14, 15 and 16, but the most recent
formal confirmation page covers 2025 July--August (published 2026 May 28,
reaching SOHO-5217), and the project administrator explicitly notes a
large confirmation backlog \citep{sungrazer2026}. The practical consequence is that an unknown
but probably substantial number of Kreutz comets visible in recent WISPR
encounters are neither identified with Earth-reported objects nor credited
to any finder in the public record.

This paper asks a simple question: how many plausible, previously
unreported Kreutz comets can be found by systematically mining the public
WISPR data of the recent encounters with a validated detector? I describe
the detector and its backtest validation (Section~2), the scan of
Encounters 22--28 (Section~3), the three candidates found (Section~4), a
geometric identity check for the Encounter~28 candidate against
Earth-based reports (Section~5), and the status of the official reports
and the outlook (Section~6). Throughout, I distinguish carefully between
a \textit{candidate} -- a track I judge to be a real comet and have
reported -- and a \textit{confirmed} PSP comet, which only the Sungrazer
project can declare. No confirmed discovery is claimed.

\section{Data and method}

\subsection{Data}

I used public WISPR Level-3 FITS images from the WISPR data archive
(\url{https://wispr.nrl.navy.mil/wisprdata}), which lists encounters up
to 28 with no account required. The Level-3 archives are large (8.4~GB
for Encounter~27 and 19~GB for Encounter~28 as declared; 9.0 and
20.0~GB respectively by HTTP HEAD), so I did not download them whole:
a remote-zip reader using HTTP range requests extracted individual
inner-telescope frames (product codes 1141/1211/1221) at 30-minute cadence
in the Kreutz visibility windows of each encounter, plus sparser sampling
elsewhere. Coordinates in this paper are WISPR-I pixel coordinates in the
$960\times1024$ frame with origin at the lower left, the convention of the
official PSP comet position lists.

\subsection{Detector}

The detector is designed around the known appearance of Kreutz comets in
WISPR-I: compact heads moving leftwards and upwards
($v_x\simeq-18$ to $-39$~px~h$^{-1}$, $v_y\simeq+7$ to
$+14$~px~h$^{-1}$, $v_y/|v_x|\simeq0.38$--0.41 in the official position
lists) in the lower-left region of the field, superposed on a bright,
slowly varying streamer and dust-band background. The pipeline is:

\begin{enumerate}
\item restrict to the region of interest $x<460$, $y<360$ px, bin
$2\times2$, and clip the Level-3 images;
\item form running differences with a lag of about 1~h, which suppresses
the quasi-static streamer/dust band (in a test on Encounter~12 the band
signal-to-noise ratio, SNR, falls from 9.6 to 3.3) while preserving moving
comets;
\item apply a difference-of-Gaussians filter and mask stars using their
measured drift in each encounter;
\item exclude rolled frames using the encounter summary files;
\item shift-and-add (stack) along quadratic tracks on a grid of
$v_x=-50$ to $-18$~px~h$^{-1}$ with $v_y=-0.39\,v_x\pm3$~px~h$^{-1}$ over
$\pm3$~h windows, using a trimmed mean and a robust median-absolute-deviation
SNR;
\item merge detections into tracks and apply a vetting filter
($\geq4$ detections, span $\geq3$~h, fitted
$-55\leq v_x\leq-14$~px~h$^{-1}$, $2\leq v_y\leq26$~px~h$^{-1}$, fit
residuals $\leq35$~px, stack SNR $\geq7.5$).
\end{enumerate}

Quantitative morphology metrics (compactness, fraction of positive frames)
do \textit{not} separate comets from dust bands in WISPR data; complete
visual vetting is therefore an essential part of the method. Every track
passing the filter was inspected on three-epoch contact sheets
($t-2$~h, $t$, $t+2$~h) and, for plausible cases, animated blink sequences,
and positions were measured frame by frame by centroiding the
difference-filtered images.

\subsection{Backtest validation}

The detector was validated on synoptic Kreutz windows of Encounters 12, 13
and 15 containing six known PSP comets, before being applied to the recent
encounters (Table~\ref{tab:backtest}). It recovers four of the six known
PSP comets at detector level (67\%), including the bright PSP-001 and
PSP-002 at stack SNR $\simeq11$--12 and, in the same Encounter~13 window,
the Earth-known SOHO-4520 at SNR 102. The two missed objects are PSP-004
(window edge plus dust band) and PSP-016 (not isolated). The faint
PSP-003 and PSP-007 are recovered only as short tracks below the full
vetting filter, so the 67\% figure is a detector-level recall, not a
completeness estimate for faint comets under the operational filter. After visual
vetting, 0--1 false tracks per encounter survive, at a cost of 10--19
visual inspections per encounter.

The sensitivity statement is therefore explicit: the search recovers
bright and medium Kreutz comets, of the class of PSP-001/002 and brighter;
objects as faint as PSP-003/007 appear only marginally, and fainter
objects are not excluded by a null result. The region of interest and the
Kreutz motion prior also mean that non-group comets and anomalous
geometries are outside the scope of this search, and coverage within about
one day of PSP perihelion is degraded by peri-perihelion dust bands.

\begin{table*}
\caption{Backtest of the detector on windows containing known PSP comets. PSP-003 and PSP-007 are recovered only as short tracks below the full vetting filter (see text).}
\label{tab:backtest}
\begin{center}
\small
\resizebox{\ifdim\width>\textwidth\textwidth\else\width\fi}{!}{%
\begin{tabular}{lcccc}
\toprule
Encounter & Frames & Known in window & Recovered & False after vetting \\
\midrule
E12 (2022 May 27--30) & 134 & PSP-001, PSP-016 & PSP-001 & 0 \\
E13 (2022 Sep 1--3) & 120 & PSP-002/003/004, SOHO-4520 & PSP-002, PSP-003, SOHO-4520 & 0--1 \\
E15 (2023 Mar 12--14) & 87 & PSP-007 & PSP-007 & 0 \\
\bottomrule
\end{tabular}}
\end{center}
\end{table*}

\section{Scan of Encounters 22--28}

I scanned the Kreutz windows of Encounters 22--28 (Table~\ref{tab:scan}):
1\,438 frames in total in the main Kreutz windows, with 1\,252 tracks
merged by the detector and 215 tracks passing the vetting filter and
inspected visually. Encounter~27 (2026 March) yielded no plausible
candidate in its main window (2026 March 6--11; 27 tracks vetted, all dust
bands, streaks or voids), although Earth-based Kreutz reports exist for
2026 March 7, 8 and 11; those objects are presumably below my threshold
or masked by the dust band in WISPR. Encounter~22 was likewise null.
Encounter~24 (212 of 213 scheduled frames analysed; one frame could not
be retrieved) contains several real comet heads (stack SNR up to 155), but
in a window crowded with at least nine known SOHO/CCOR comets
(SOHO-5209--5213, CCOR-0048--0051), so no novelty can be claimed without
orbital propagation. In Encounter~25 the one real head (2025 September 13,
SNR 22.4) is the peculiar Kreutz comet already found by others. The
remaining encounters produced the three candidates of Section~4.

\begin{table*}
\caption{Coverage of the Encounter 22--28 scan. Windows are the Kreutz
visibility windows searched at 30-minute cadence.}
\label{tab:scan}
\begin{center}
\small
\resizebox{\ifdim\width>\textwidth\textwidth\else\width\fi}{!}{%
\begin{tabular}{llcccl}
\toprule
Enc. & Window (UTC) & Frames & Tracks & Vetted & Outcome \\
\midrule
E22 & 2024 Dec 19--23 & 212 & 200 & 35 & null \\
E23 & 2025 Mar 18--22 & 214 & 173 & 29 & candidate A \\
E24 & 2025 Jun 13--18 & 212 & 196 & 33 & known objects only \\
E25 & 2025 Sep 11--14 & 192 & 182 & 28 & known object only \\
E26 & 2025 Dec 8--12 & 194 & 144 & 23 & candidate B \\
E27 & 2026 Mar 6--11 & 199 & 171 & 27 & null \\
E28 & 2026 Jun 1--7 & 215 & 186 & 40 & candidate C \\
\bottomrule
\end{tabular}}
\end{center}
\end{table*}

\section{The three candidates}

\begin{figure*}
\begin{center}
\includegraphics[width=\textwidth]{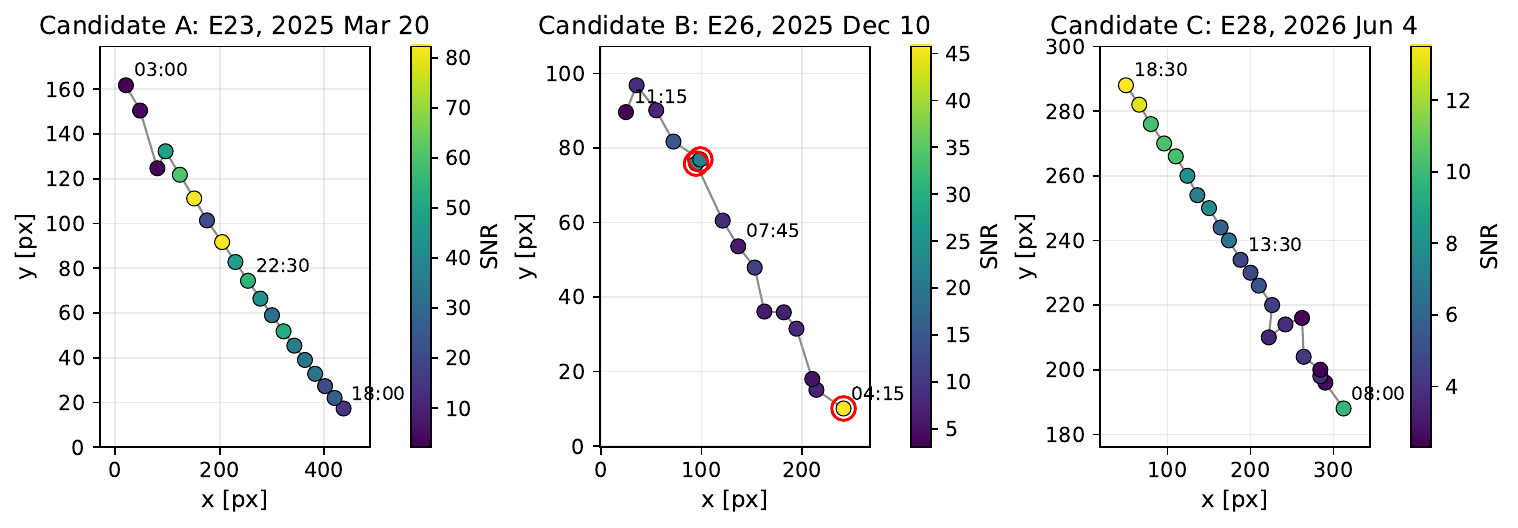}
\end{center}
\caption{Measured WISPR-I tracks of the three candidates (pixel
coordinates, origin lower left; colour = per-frame SNR; labels = UTC time
of first, middle and last measured positions). All three tracks move
leftwards and upwards through the lower-left of the inner telescope, as
expected for Kreutz comets in WISPR. Red rings in the centre panel mark
streak-contaminated measurements of candidate~B (see text).}
\label{fig:tracks}
\end{figure*}

Figure~\ref{fig:tracks} shows the measured tracks of the three candidates
in WISPR-I coordinates, and Figure~\ref{fig:snr} their per-frame SNR
evolution. Complete measured positions are given in the Appendix and in
the supplementary CSV files. None of the three objects is in the official
PSP-001--020 list, which ends in 2023; no PSP-021 or later designation was
found in a web search on 2026 December 16, although PSP reports are made
by e-mail to the Sungrazer project and are not all publicly visible, so
absence from the public list is not proof that an object is unreported.

\begin{figure*}
\begin{center}
\includegraphics[width=\textwidth]{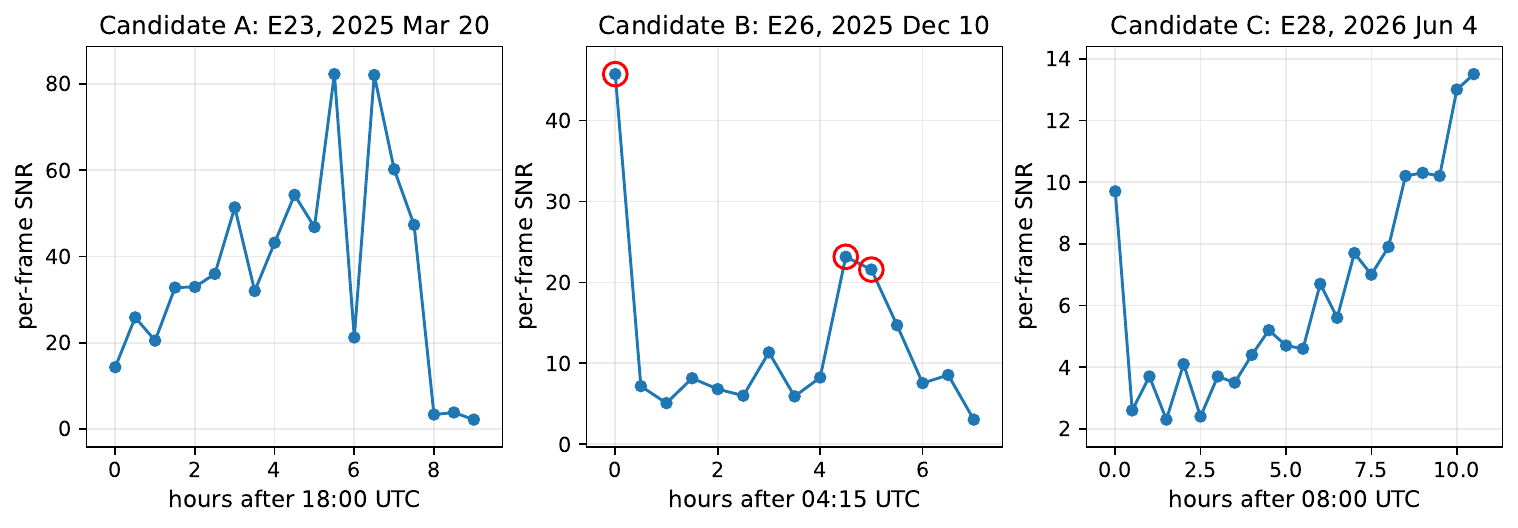}
\end{center}
\caption{Per-frame signal-to-noise ratio of the three candidates, as a
function of time since the first measured position. Candidate~A is bright
until it fades after 01:30~UTC; candidate~C strengthens towards field
exit, as expected for a Kreutz comet approaching the Sun; candidate~B is
faint but coherent, with red rings marking streak-contaminated points.}
\label{fig:snr}
\end{figure*}

\subsection{Candidate A: Encounter 23, 2025 March 20}

\begin{figure*}
\begin{center}
\includegraphics[width=0.85\textwidth]{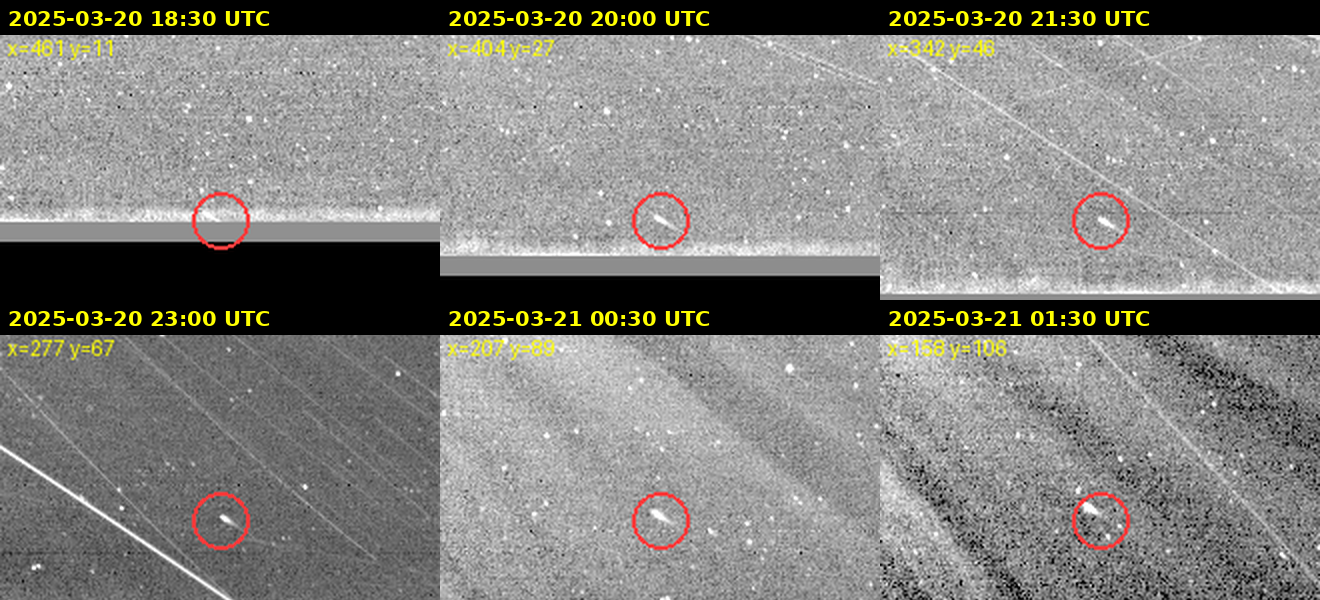}
\end{center}
\caption{Candidate A (Encounter~23, 2025 March 20): raw Level-3 WISPR-I
cutouts centred on the predicted track position (red circle), at the UTC
times labelled. The compact bright head is evident in every panel.}
\label{fig:e23}
\end{figure*}

The brightest object of the scan is a certain Kreutz comet on the evening
of 2025 March 20 (Figure~\ref{fig:e23}). Best detection at
2025 March 20 22:30:09~UTC, $(x,y)=(254,74)$, with
$v_x=-46$~px~h$^{-1}$, $v_y=+14.9$~px~h$^{-1}$, stack SNR 96.4, with 12
detector detections over a 7~h span. I measured 19 positions at
30-minute cadence from $(437,17)$ at 18:00~UTC to $(21,162)$ at
03:00~UTC on March 21 (Appendix). The bright arc runs to $(97,132)$ at
01:30~UTC, with per-frame peak SNR 14--82 and offsets from the quadratic
model $\leq3.4$~px until 23:30~UTC; the last three points fade to
SNR $\simeq2$--4 with larger centroid offsets, as expected near field
exit. The head is compact and obvious in every bright-arc frame. I assess
the probability that this is a real comet at $\simeq99\%$ (subjective
estimate, as for all probabilities quoted in this paper).

Its identity is the open question. The official Encounter~23 summary
states that a few Kreutz sungrazers are visible with identities still to
be determined. Confirmed Earth-based Kreutz comets in the same days are
CCOR-0026 (2025 March 19) and CCOR-0027 (2025 March 20); a second, faint
coherent WISPR track on 2025 March 19 evening in my scan is a plausible
counterpart of CCOR-0026 and is not claimed. For candidate~A I cannot
exclude, from public data alone, identity with CCOR-0027 seen from PSP,
nor that it is a third object: no CCOR/SOHO Kreutz was confirmed on
2025 March 21--24 (the next is SOHO-5186 on March 25), and four Kreutz
comets were confirmed from CCOR on March 17 alone, so the stream was
active. The Encounter 22/23 data were released around 2025 September, and
a WISPR report by another finder, made by e-mail, would not be publicly
visible. My honest estimate of the probability of new discovery credit
for this candidate is 20--35\%.

\subsection{Candidate B: Encounter 26, 2025 December 10}

\begin{figure*}
\begin{center}
\includegraphics[width=0.85\textwidth]{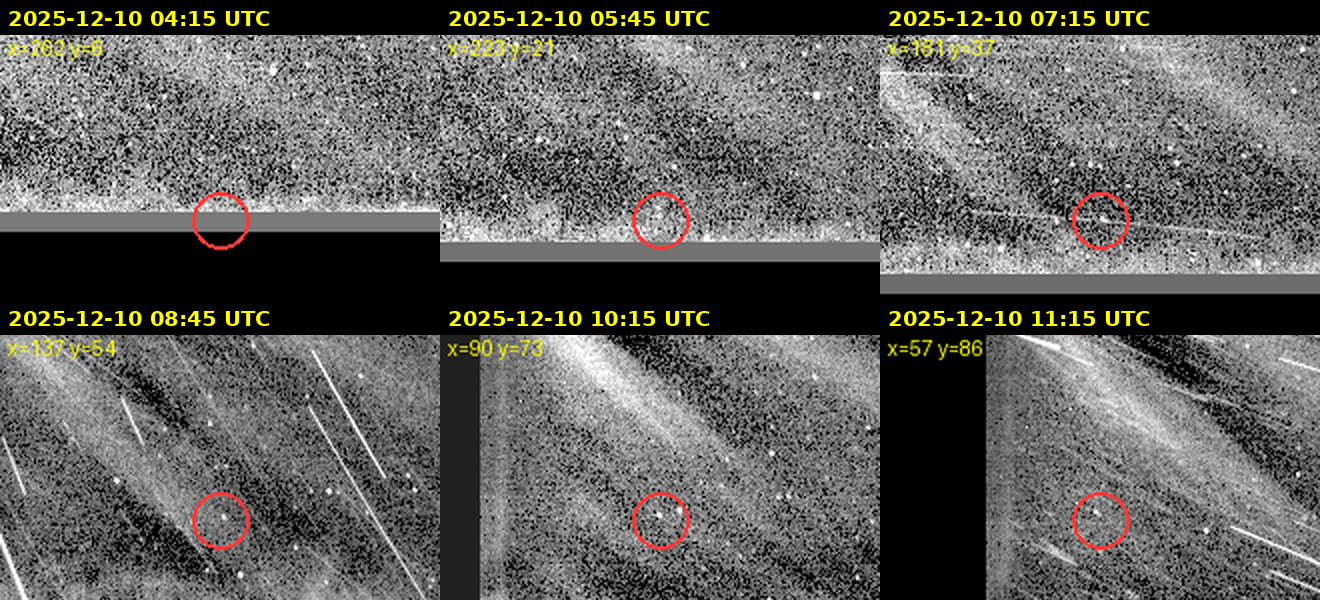}
\end{center}
\caption{Candidate B (Encounter~26, 2025 December 10): raw Level-3
WISPR-I cutouts centred on the predicted track position (red circle), at
the UTC times labelled. The faint head moves coherently through a field
of dust streaks.}
\label{fig:e26}
\end{figure*}

A faint but coherent Kreutz candidate appears on the morning of
2025 December 10 in Encounter~26 (Figure~\ref{fig:e26}). Best detection at
07:15:11~UTC, $(x,y)=(152,48)$, with $v_x=-30$~px~h$^{-1}$,
$v_y=+11.7$~px~h$^{-1}$, stack SNR 14.3, five detector detections over a
6~h span and fit residuals of 4~px. I measured 15 positions from
$(241,10)$ at 04:15~UTC to $(25,90)$ at 11:15~UTC (Appendix). The
coherent core runs from 05:45 to 10:45~UTC with per-frame peak SNR
5--15 and offsets $\leq1.4$~px between 05:45 and 08:15~UTC. Three points
are streak-contaminated and are not used in the assessment: the first
point (peak SNR 45.7) and the 08:45 and 09:15~UTC points (peak SNR 23.2
and 21.6, offsets 14.7 and 10.1~px), marked by red rings in
Figures~\ref{fig:tracks} and \ref{fig:snr}. The head is weak and embedded in a field of dust
streaks, so the track is less clean than candidate~A, but the trajectory
and per-frame coherence are convincing. No Earth-based Kreutz report was
found between 2025 December 8 and 16 (the nearest are on December 7 and
17), and the Encounter~26 summary again lists Kreutz sungrazers with
identities to be determined. I assess the probability that the object is
real at 70--80\%, and the overall probability of new discovery credit at
35--45\%.

\subsection{Candidate C: Encounter 28, 2026 June 4}

\begin{figure*}
\begin{center}
\includegraphics[width=0.8\textwidth]{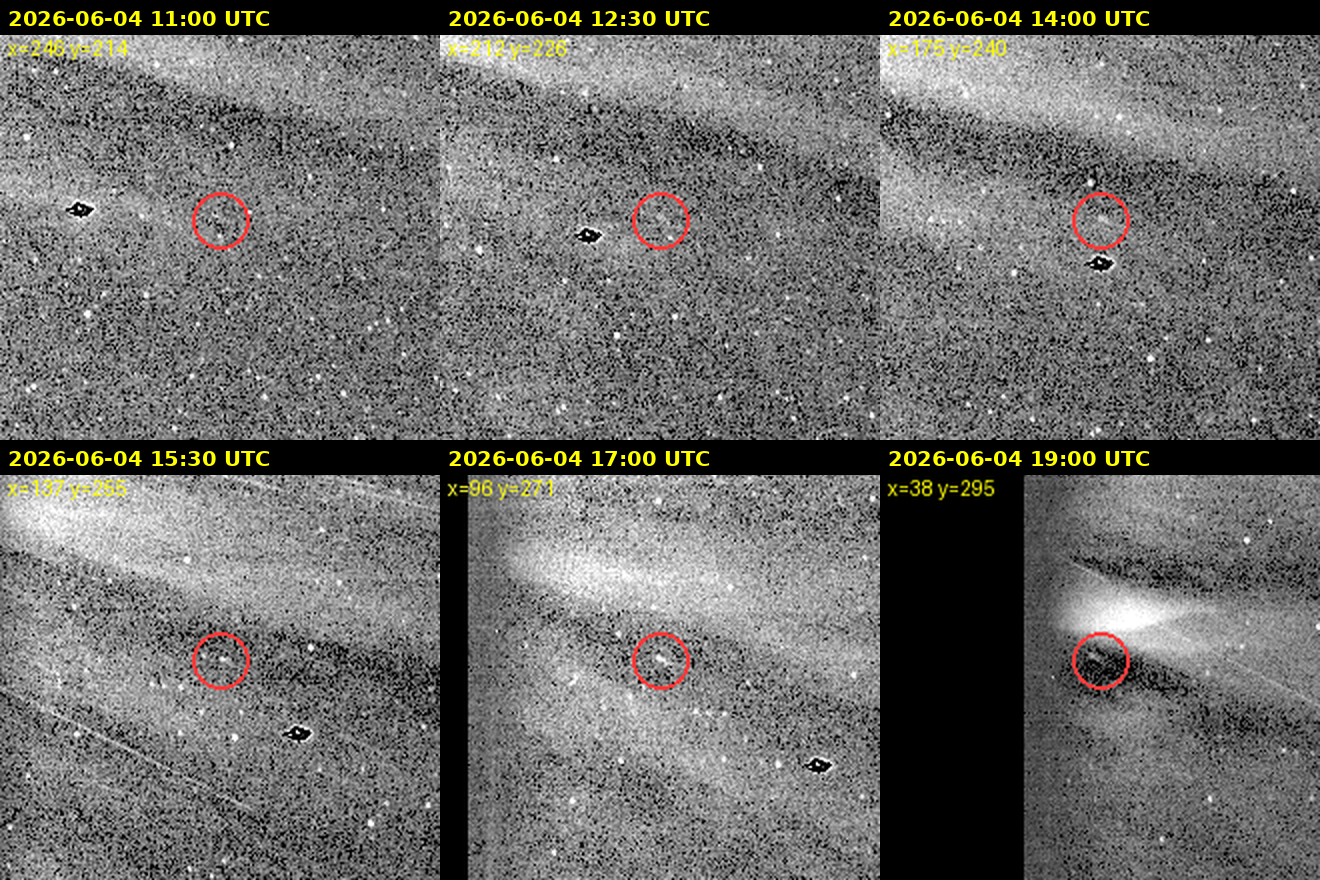}
\end{center}
\caption{Candidate C (Encounter~28, 2026 June 4): raw Level-3 WISPR-I
cutouts centred on the predicted track position (red circle), at the UTC
times labelled. The weak compact head strengthens towards field exit.}
\label{fig:e28}
\end{figure*}

The most recent candidate is a plausible Kreutz comet on 2026 June 4 in
Encounter~28 (Figure~\ref{fig:e28}). Best detection at 15:00:28~UTC,
$(x,y)=(150,250)$, with $v_x=-26$~px~h$^{-1}$, $v_y=+10.1$~px~h$^{-1}$,
stack SNR 23.8 -- the highest in the window after dust bands -- with 12
detector detections, fit residuals 17~px, and 94\% of frames positive
along the track. I measured 22 positions at 30-minute cadence from
$(312,188)$ at 08:00~UTC to $(50,288)$ at 18:30~UTC, a 10.5~h arc
(Appendix). After an initially contaminated point (SNR 9.7 at 08:00~UTC),
the per-frame SNR rises from $\simeq2$--4 in the morning to 13.5 towards
field exit, the expected behaviour of a
Kreutz comet approaching the Sun. Trajectory and speed match the known
PSP Kreutz comets. I assess the probability that the object is a real
comet at $\simeq85\%$. Its identity relative to Earth-based reports is
examined in Section~5.

\section{Identity check for candidate C}

Kreutz comets were reported from Earth (CCOR-1 and LASCO C2) on 2026
June 7, 8 and 9 -- at least five distinct objects, with incompatible C2
entry positions and CCOR-1 entries on successive days. No Kreutz report
dated 2026 June 5 or 6 was found in the Sungrazer report list. The
question is whether candidate~C, seen by WISPR on June 4, could be one of
the June 7--9 objects seen earlier from PSP.

I modelled this geometrically. Assumptions, stated explicitly: typical
Kreutz parabolic elements for both subgroups (Subgroup~I
$q=0.0051$~au, $\Omega=4.0^{\circ}$, $\omega=83.0^{\circ}$,
$i=144.5^{\circ}$; Subgroup~II $q=0.00775$~au, $\Omega=347.7^{\circ}$,
$\omega=69.6^{\circ}$, $i=142.0^{\circ}$; plus a third typical-element variant), with time from perihelion from Barker's equation; PSP on its
final orbit ($a=0.388$~au, $e=0.882$, period 88~d, Encounter~28 perihelion
2026 June 8), at heliocentric distance $r\simeq0.24$~au on June 4 morning,
with the PSP perihelion longitude varied over $255^{\circ}$--$290^{\circ}$
for sensitivity; and a linear pixel-to-angle mapping for WISPR-I
(elongation $13.5^{\circ}$--$53^{\circ}$, binned plate scale
$\simeq2.4$~arcmin~px$^{-1}$), under which candidate~C moves from total
elongation $\simeq29.0^{\circ}$ at 08:00~UTC to $\simeq17.9^{\circ}$ at
18:30~UTC.

The result is unambiguous in sign and large in margin
(Table~\ref{tab:identity}). The observed elongation arc matches a
perihelion around 2026 June 5, 08--12~UTC, when the comet would have been
at $r\simeq0.11$~au ($\simeq23\,R_{\odot}$) on June 4 morning. A Kreutz
comet with perihelion on June 7 would instead have been at
$44^{\circ}$--$56^{\circ}$ elongation from PSP on June 4 morning -- at
the right edge of WISPR-I or in the outer telescope -- and one with
perihelion on June 8--9 at $\gtrsim53^{\circ}$, outside WISPR-I entirely,
inconsistent with the observed track at $x=312\rightarrow50$ in the
lower-left of the inner telescope. The June 7--9 Earth reports imply
perihelia from the morning of June 7 onwards, at least about two days
after the candidate's inferred perihelion. Empirical calibration agrees:
known WISPR Kreutz comets with SOHO counterparts (e.g. SOHO-4518 and
SOHO-4520 in Encounter~13) are visible in WISPR on the same days as in
LASCO, close to their own perihelia, not 3--4 days before.

For the inferred perihelion, expected Earth-side entries would have been
LASCO C3 on about June 3 evening, CCOR-1 on June 4, 16--20~UTC (during
the WISPR arc), and LASCO C2 on June 5, 04--08~UTC. The absence of
June 5--6 reports suggests the object was too faint for CCOR/C2 or
disrupted before C2 entry; PSP-0001 is a direct precedent, a WISPR Kreutz
comet with no reported SOHO counterpart, interpreted as too faint for
LASCO C3.

I therefore classify candidate~C as \textit{probably distinct} from all
June 7--9 reports -- distinct with high geometric confidence -- stopping
short of absolute certainty for three stated reasons: the June 5--6 report
list was checked by targeted searches rather than an exhaustive paginated
dump; the model uses typical Kreutz elements and an approximate PSP
position rather than Horizons ephemerides and WISPR world-coordinate
system astrometry; and the Kreutz identification, while plausible, is not
an orbital fit. Reconciling candidate~C with a June 7--9 perihelion would
require elongation errors of $15^{\circ}$--$30^{\circ}$, far larger than
any plausible model uncertainty.

\begin{table*}
\caption{Identity check for candidate C: predicted elongation from PSP on
2026 June 4 as a function of assumed perihelion date, compared with the
observed arc $29.0^{\circ}\rightarrow17.9^{\circ}$ (08:00 to 18:30~UTC).}
\label{tab:identity}
\begin{center}
\small
\resizebox{\ifdim\width>\textwidth\textwidth\else\width\fi}{!}{%
\begin{tabular}{lccc}
\toprule
Assumed perihelion & $r$ on Jun 4 08 UTC & Predicted elongation & Verdict \\
\midrule
2026 Jun 5, 08--10 UTC & 0.105--0.111 au & $25.6^{\circ}$--$26.9^{\circ}\rightarrow17.8^{\circ}$--$19.5^{\circ}$ & compatible \\
2026 Jun 6, 00 UTC & 0.150 au & $33^{\circ}$--$39^{\circ}\rightarrow28^{\circ}$--$33^{\circ}$ & too far right \\
2026 Jun 7, 00 UTC & 0.207 au & $44^{\circ}$--$56^{\circ}$ & field edge/outside \\
2026 Jun 8, 00 UTC & 0.257 au & $53^{\circ}$--$70^{\circ}$ & outside WISPR-I \\
2026 Jun 9, 00 UTC & 0.302 au & $57^{\circ}$--$83^{\circ}$ & outside WISPR-I \\
\bottomrule
\end{tabular}}
\end{center}
\end{table*}

\section{Discussion and status of the reports}

Three candidates from seven encounters, at a vetting cost of a few dozen
visual inspections per encounter, show that systematic mining of recent
WISPR data is a productive and largely unexploited discovery channel. The
encounter summary pages have been telling me, in effect, that unidentified
Kreutz comets are present in the data; a validated detector plus visual
vetting turns that qualitative statement into measured positions that the
Sungrazer project can identify. The same approach should be applied to
Encounters 29 and 30 when their data are released (expected in 2027, after
the January 2027 downlink and the usual $\simeq3$-month release lag), and
could be extended to earlier encounters and to the WISPR outer telescope.

All three candidates were reported by e-mail to the Sungrazer project
(\texttt{sungrazer@}\allowbreak\texttt{nrl.navy.mil}) on 2026 December 16, with animations,
montages and position tables; a follow-up message with the Section~5
identity analysis for candidate~C was sent the same day. E-mail is the
official reporting route for PSP/WISPR comets, as the Sungrazer web report
form covers only LASCO C2/C3 and CCOR1/CCOR2. If confirmed as new, each
object would receive a PSP designation and the finder would be credited
personally in the Sungrazer PSP list; no personal IAU comet name is
expected for discoveries from public data. Given the confirmation backlog
described in Section~1, official identification may take months or longer. At the time of submission of
this paper, no Sungrazer identification or PSP designation for any of the
three candidates has been received, and the candidates are presented
strictly as candidates awaiting official confirmation. If a candidate is
subsequently identified with a known object, that outcome will supersede
the novelty estimates given here.

I emphasise the limitations. Visual vetting is subjective, although the
backtest false-track rate is measured. Identities are assessed without
orbital propagation against LASCO/CCOR pixel data, except for the
geometric check of Section~5. Sensitivity is limited to bright and medium
Kreutz comets; the null encounters do not exclude fainter objects, and
non-Kreutz geometries are outside the search. The probabilities quoted for
reality and novelty are stated estimates, not certainties. Within those
limits, the three candidates are, to my knowledge, the first systematic
WISPR Kreutz candidates reported from Encounters 23, 26 and 28, and they
illustrate a general point: in the present era of large public archives
and long confirmation queues, careful mining of neglected data sets
remains a viable route to new comet discoveries, including for independent
researchers.

\section*{Acknowledgements}
I thank the Parker Solar Probe and WISPR teams for the public data
archive, and the Sungrazer project for maintaining the comet report and
confirmation lists. This research has made use of NASA's Astrophysics Data
System. I thank the Sungrazer project administrator in advance for the
identification work on the three candidates reported here.

{\sloppy
\par}

\appendix
\section{Measured positions}
Complete measured positions are given in Tables~\ref{tab:posA}--\ref{tab:posC}
and as supplementary CSV files
(\texttt{positions\_E23\_}\allowbreak\texttt{20250320.csv},
\texttt{positions\_E26\_}\allowbreak\texttt{20251210.csv},
\texttt{positions\_E28\_}\allowbreak\texttt{20260604.csv}), which also list the quadratic-model
predicted positions and offsets. Coordinates are WISPR-I pixels,
$960\times1024$, origin lower left, rounded to the nearest pixel here.
SNR is the per-frame peak signal-to-noise ratio in the
difference-filtered images.

\begin{table}[htbp]
\caption{Candidate A (E23) complete measured positions.}
\label{tab:posA}
\begin{center}
\footnotesize
\begin{tabular}{lccc}
\toprule
UTC & $x$ & $y$ & SNR \\
\midrule
2025-03-20 18:00 & 437 & 17 & 14.3 \\
2025-03-20 18:30 & 420 & 22 & 25.9 \\
2025-03-20 19:00 & 402 & 27 & 20.5 \\
2025-03-20 19:30 & 383 & 33 & 32.8 \\
2025-03-20 20:00 & 363 & 39 & 32.9 \\
2025-03-20 20:30 & 343 & 45 & 36.0 \\
2025-03-20 21:00 & 322 & 52 & 51.4 \\
2025-03-20 21:30 & 300 & 59 & 32.0 \\
2025-03-20 22:00 & 278 & 66 & 43.2 \\
2025-03-20 22:30 & 254 & 74 & 54.3 \\
2025-03-20 23:00 & 230 & 83 & 46.8 \\
2025-03-20 23:30 & 205 & 92 & 82.2 \\
2025-03-21 00:00 & 176 & 101 & 21.2 \\
2025-03-21 00:30 & 151 & 111 & 82.0 \\
2025-03-21 01:00 & 124 & 122 & 60.2 \\
2025-03-21 01:30 & 96 & 132 & 47.3 \\
2025-03-21 02:00 & 81 & 125 & 3.4 \\
2025-03-21 02:30 & 48 & 150 & 3.8 \\
2025-03-21 03:00 & 21 & 162 & 2.2 \\
\bottomrule
\end{tabular}
\end{center}
\end{table}
\begin{table}[htbp]
\caption{Candidate B (E26) complete measured positions. The 04:15, 08:45 and 09:15 UTC points are streak-contaminated (see text).}
\label{tab:posB}
\begin{center}
\footnotesize
\begin{tabular}{lccc}
\toprule
UTC & $x$ & $y$ & SNR \\
\midrule
2025-12-10 04:15 & 241 & 10 & 45.7 \\
2025-12-10 04:45 & 214 & 15 & 7.2 \\
2025-12-10 05:15 & 210 & 18 & 5.1 \\
2025-12-10 05:45 & 194 & 32 & 8.2 \\
2025-12-10 06:15 & 182 & 36 & 6.8 \\
2025-12-10 06:45 & 162 & 36 & 6.0 \\
2025-12-10 07:15 & 153 & 48 & 11.3 \\
2025-12-10 07:45 & 136 & 54 & 5.9 \\
2025-12-10 08:15 & 121 & 60 & 8.2 \\
2025-12-10 08:45 & 94 & 76 & 23.2 \\
2025-12-10 09:15 & 99 & 77 & 21.6 \\
2025-12-10 09:45 & 72 & 82 & 14.7 \\
2025-12-10 10:15 & 55 & 90 & 7.5 \\
2025-12-10 10:45 & 35 & 97 & 8.6 \\
2025-12-10 11:15 & 25 & 90 & 3.0 \\
\bottomrule
\end{tabular}
\end{center}
\end{table}
\begin{table}[htbp]
\caption{Candidate C (E28) complete measured positions.}
\label{tab:posC}
\begin{center}
\footnotesize
\begin{tabular}{lccc}
\toprule
UTC & $x$ & $y$ & SNR \\
\midrule
2026-06-04 08:00 & 312 & 188 & 9.7 \\
2026-06-04 08:30 & 290 & 196 & 2.6 \\
2026-06-04 09:00 & 284 & 198 & 3.7 \\
2026-06-04 09:30 & 284 & 200 & 2.3 \\
2026-06-04 10:00 & 264 & 204 & 4.1 \\
2026-06-04 10:30 & 262 & 216 & 2.4 \\
2026-06-04 11:00 & 242 & 214 & 3.7 \\
2026-06-04 11:30 & 222 & 210 & 3.5 \\
2026-06-04 12:00 & 226 & 220 & 4.4 \\
2026-06-04 12:30 & 210 & 226 & 5.2 \\
2026-06-04 13:00 & 200 & 230 & 4.7 \\
2026-06-04 13:30 & 188 & 234 & 4.6 \\
2026-06-04 14:00 & 174 & 240 & 6.7 \\
2026-06-04 14:30 & 164 & 244 & 5.6 \\
2026-06-04 15:00 & 150 & 250 & 7.7 \\
2026-06-04 15:30 & 136 & 254 & 7.0 \\
2026-06-04 16:00 & 124 & 260 & 7.9 \\
2026-06-04 16:30 & 110 & 266 & 10.2 \\
2026-06-04 17:00 & 96 & 270 & 10.3 \\
2026-06-04 17:30 & 80 & 276 & 10.2 \\
2026-06-04 18:00 & 66 & 282 & 13.0 \\
2026-06-04 18:30 & 50 & 288 & 13.5 \\
\bottomrule
\end{tabular}
\end{center}
\end{table}
\end{document}